# Transport-Aware Adaptive Entangling Gates for Trapped-Ion Quantum Computing

Qingqing Duan

MoonQuest Computing (Beijing) Co., Ltd., Beijing, China

moonquest.qduan@gmail.com

## Abstract

Considerable effort has been devoted to minimising the motional excitation of trapped ions during transport. However, the extent to which residual motion affects a subsequent entangling gate depends on how the excitation is distributed amongst the vibrational modes. Here, we investigate two mechanisms by which coherent motion affects microwave-driven Mølmer–Sørensen gates. Incomplete closure of the spin-dependent trajectories in phase space gives rise to a phase which depends on the initial coherent displacement. In addition, owing to anharmonic coupling, excitation of one mode can alter the frequency of another. We show that, for a fixed amount of coherent motional energy, redistributing the excitation between two modes can reverse the relative effectiveness of adjusting the drive frequency and the starting time of the gate. Exploiting this dependence, we propose transport-aware adaptive entangling gates, in which the complex mode amplitudes predicted from the transport voltages are used to select both parameters. We simulate a 28-ion system with 84 vibrational modes and 111 control electrodes. For a residual frequency uncertainty of ±20 Hz, the fraction of cases in which a 150 μs gate achieves an average fidelity of at least 99.9% increases from 84.06% for a calibrated fixed gate to 98.59% for the adaptive gate under the same current constraints. Requiring at least 99% of cases to meet this fidelity criterion, we obtain reductions in mean cooling time of 50.9% and 67.7% for two ensembles of transport waveforms. The corresponding reductions in mean local execution time are 14.2% and 19.3%, respectively, before allowance for additional control latency. These results show how knowledge of the motional state can relax the requirements on motional state preparation for high-fidelity entangling gates.

## I. Introduction

One of the attractive features of trapped-ion quantum computing is that the ions carrying the quantum information can be moved from one region of a trap to another. Two ions held some distance apart can be brought together to perform an entangling gate and subsequently separated to take part in operations with other ions. This forms the basis of the quantum charge-coupled device (QCCD) architecture, in which the number of qubits can be increased by extending the array of trapping regions whilst keeping the number of ions in each region relatively small [1–3]. Recent advances in the fabrication of multizone ion traps, together with the demonstration of high-fidelity quantum operations using shared current-carrying conductors [4], have provided considerable flexibility in the spatial arrangement of the ions and the implementation of quantum operations. The efficiency with which ions can be transported between different regions of the trap and subsequently used to perform high-fidelity quantum operations is therefore of particular importance to the scalability of trapped-ion quantum processors.

In transporting an ion, the voltages applied to a number of electrodes are varied so as to move the minimum of the confining potential from its initial to its final position. If the potential is moved sufficiently slowly, the ion follows the minimum with little additional excitation. At shorter transport times, the ion may continue to oscillate about its new equilibrium position after the potential has come to rest. Considerable effort has therefore been devoted to achieving rapid ion transport whilst minimising the residual motional excitation [5–7]. For example, the coherent motion of an ion can be cancelled by applying a suitably timed impulse at the end of the transport [6]. Alternatively, the voltage waveforms applied to the transport electrodes can themselves be optimised to minimise the excitation on arrival [7]. Where appreciable excitation remains, additional cooling may be required prior to the application of an entangling gate, thereby offsetting some of the advantage gained by reducing the transport time.

The sensitivity of an entangling gate to the initial motional state of the ions depends, however, on the nature of the interaction used to implement the gate. In a Mølmer–Sørensen (MS) gate, the interaction between the internal states of two ions is mediated by their common vibrational modes [8]. An important feature of this interaction is that, within the linear spin-dependent force approximation, the internal and motional states of the ions are disentangled at the end of the gate provided that the spin-dependent trajectories in phase space are closed. A variety of pulse modulation techniques have been developed to achieve simultaneous closure of the trajectories of several vibrational modes and to reduce the sensitivity of the gate to fluctuations in the mode frequencies [9–11]. In the presence of a residual spin-dependent displacement, the phase acquired by the qubits depends on both the amplitude and the phase of the initial coherent motion. Ruzic *et al.* [12] have investigated this dependence and shown that even limited control over the phase of the coherent excitation can lead to an appreciable reduction in the gate error.

A further effect arises from the anharmonicity of the confining and Coulomb potentials. Owing to the nonlinear coupling between vibrational modes, excitation of one mode can give rise to a shift in the frequency of another [13]. Consequently, a mode which couples only weakly to the applied spin-dependent force may nevertheless have an appreciable effect on the fidelity of the gate through its influence on the frequency of a mode which couples strongly to the force. Furthermore, whilst the phase of the initial coherent displacement varies with the time elapsed between the end of transport and the application of the gate, the frequency shift associated with the excitation of a weakly anharmonic oscillator is, to lowest order, determined by its motional occupation. The relative importance of these two effects is therefore expected to depend on the distribution of the excitation amongst the vibrational modes, even for a given total motional energy.

In a multizone ion trap, the voltage waveforms used to transport the ions also provide information about their subsequent motion. Given the spatial distribution of the electric potentials produced by the individual electrodes and the temporal variation of the applied voltages, the positions and velocities of the ions at the end of transport can be calculated. Projection of these quantities onto the vibrational modes of the ions in the final trapping potential yields the complex amplitudes of the coherent excitations. Since the voltage waveforms are generally known in advance, it is possible, in principle, to predict the motional state of the ions prior to their arrival and to utilise this information in determining the parameters of the subsequent quantum operation, without the need for an additional motional measurement following each transport operation.

Here, we exploit this property to propose transport-aware adaptive entangling gates for trapped-ion quantum computing. We investigate the influence of multimode coherent motion on microwave-driven MS gates in a system of 28 ions, taking into account both the direct contribution of the initial coherent displacements to the gate error and the changes in the vibrational mode frequencies arising from anharmonic coupling. By varying the distribution of the excitation amongst the modes whilst keeping either the total coherent occupation or the total harmonic energy constant, we establish the conditions under which adjustment of the drive frequency, the starting time of the gate, or a combination of the two is most effective. We subsequently apply this approach to motional states obtained from numerical simulations of ion transport and investigate the extent to which the information required for gate selection can be obtained from a limited number of vibrational modes. Finally, we examine the dependence of the cooling requirements and the time taken to complete a high-fidelity entangling operation on the accuracy with which the motional frequencies can be predicted. This allows us to assess the extent to which knowledge of the motional state can compensate for a reduction in the precision with which that state is prepared.

# II. Influence of coherent motion on the entangling interaction

## A. The motional state at the end of transport

We take the end of the prescribed settling interval as the origin of time. In a frame referred to the equilibrium motion of the ions in the final trap, let $\beta_m = A_m e^{i\phi_m}$ be the coherent displacement of mode $m$. Two measures of the excitation are

$$N = \sum_m |\beta_m|^2, \qquad E_{\mathrm{coh}}/h = \sum_m f_m |\beta_m|^2. \tag{1}$$

Here $f_m$ is the small-amplitude frequency of the mode and $h$ is Planck’s constant. The second expression gives the coherent energy in the harmonic approximation. Neither the zero-point energy nor the energy associated with the thermal occupation is included. Even in this approximation, fixing $N$ and fixing $E_{\mathrm{coh}}$ are different conditions.

## B. The phase of the initial displacement

Consider two components of the spin state which give rise to different forces on the ions. For a given mode, the corresponding trajectories would ideally return to their common starting point. If their end points differ by $\Delta\alpha_m$, translating the starting point by $\beta_m(t_{\mathrm{w}})$ changes their relative phase by

$$\delta\Phi_m = 2\,\mathrm{Im}\left[\Delta\alpha_m \beta_m^*(t_{\mathrm{w}})\right], \qquad \beta_m(t_{\mathrm{w}}) = \beta_m e^{-2\pi i f_m^{\mathrm{eff}} t_{\mathrm{w}}}. \tag{2}$$

The additional phase vanishes for parallel displacements and has its largest magnitude when the two displacements are at right angles. Thus an appreciable excitation may have very little effect for one starting time and a considerable effect for another. If the trajectories close, this dependence disappears. There is only one delay $t_{\mathrm{w}}$ available to us, however, and during this delay the displacements of the various modes rotate through different angles.

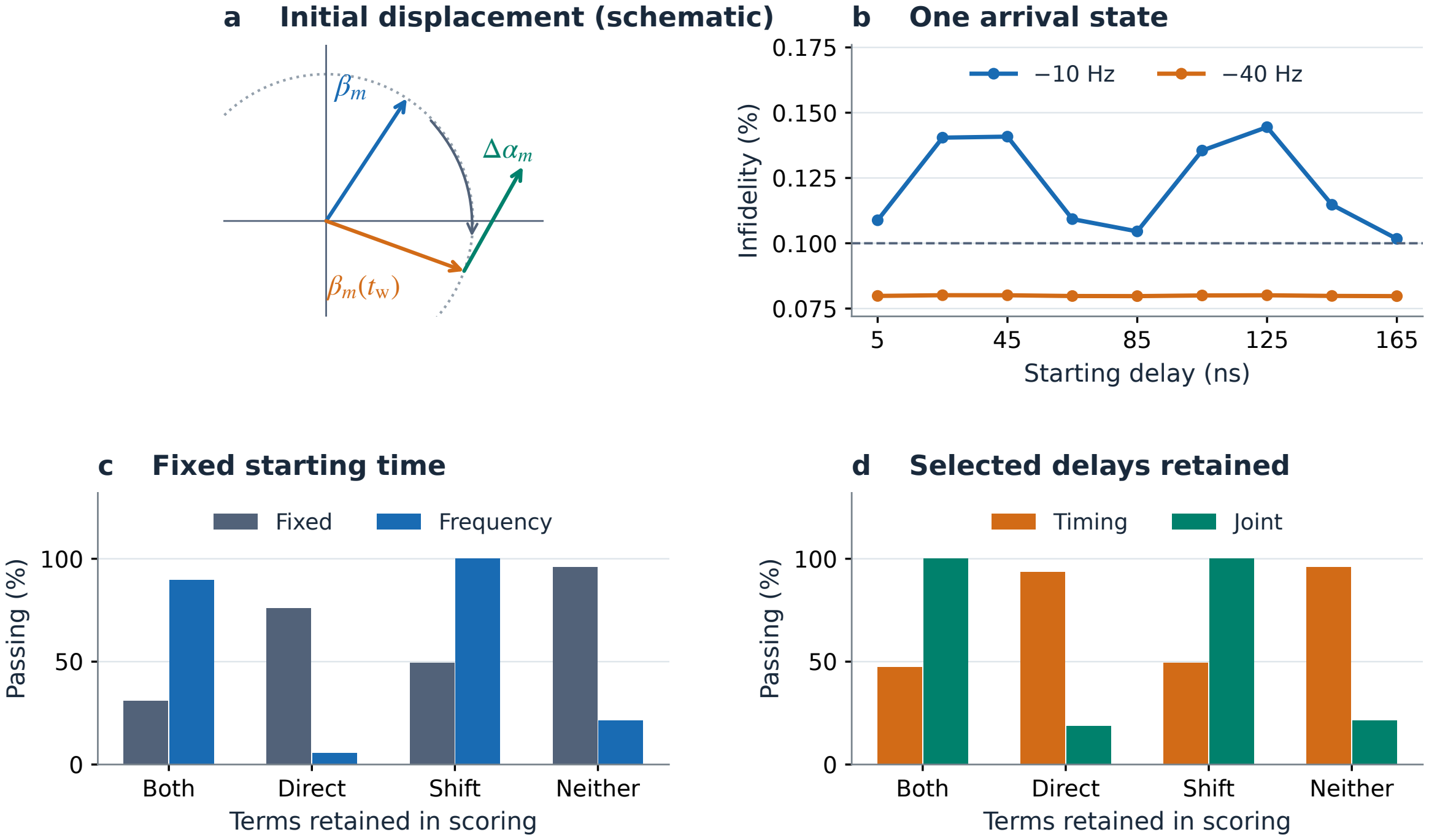

**Fig. 1. Two ways in which motion enters the gate calculation.** a, A displacement at arrival and at the start of the gate, with the residual separation of two spin-dependent trajectories indicated in green (schematic). b, Calculated error for one state in group IV of Fig. 4, at zero calibration offset and without additional perturbations. The frequency corrections are relative to the nominal command. The broken line denotes 0.1%. c,d, The commands selected for group IV at the central calibration setting and $D = 20$ Hz are held fixed as the initial coherent phase term or the motion-induced frequency shift, or both, are omitted from the evaluation. Thermal motion and external errors are retained.

### C. Motion-induced changes in frequency

To see how motion in a second mode may enter the same calculation, consider a term in the potential proportional to $q_k^2 q_m^2$, where $q_k$ and $q_m$ are normal coordinates. The curvature with respect to $q_k$ now contains a term proportional to $q_m^2$. Averaged over the oscillation of mode $m$, this term depends on its amplitude. Cubic terms also contribute through the change which they produce in the motion. To lowest order in the actions we write

$$\Delta f_k \simeq \sum_m \chi_{km} |\tilde{\beta}_m|^2. \tag{3}$$

The amplitudes $\tilde{\beta}_m$ are those obtained on transforming from the small-amplitude coordinates to the coordinates of the weakly nonlinear oscillators. A quadratic correction to an amplitude contains products of complex amplitudes and their conjugates. The interference between this correction and the linear amplitude depends on the initial phases. The leading dependence on occupation in Eq. (3) is therefore quite compatible with a phase dependence when the state is specified in the original coordinates.

### D. Choice of drive frequency and starting time

For the mode used to drive the gate, labelled 30, we distinguish a known calibration offset $c$, the shift associated with motion, and an unknown residual $\xi$. The effective mode frequency and the command for the separation of either sideband tone from the carrier are

$$f_{30}^{\mathrm{eff}} = f_{30} + c + \Delta f_{30} + \xi, \qquad \nu = f_{30} - 1/T + c + u. \tag{4}$$

Here $T$ is the duration of the pulse and $u$ is a selectable correction. The error in the intended detuning is consequently $\Delta f_{30} + \xi - u$. The predicted shift is used to choose $u$ and is never added a second time to the frequency used to assess the gate.

A delay before the pulse rotates the initial displacement. A change in drive frequency alters both the area enclosed by the trajectory and the separation of its end points. It follows from Eq. (2) that the sensitivity to the starting time can itself be altered by changing the frequency. For the state illustrated in Fig. 1b, a change of only 30 Hz considerably reduces the variation in error with starting time. The consequences of suppressing either contribution whilst retaining the selected gate are examined in Section IV B.

## III. Transport-aware gate selection

### A. From electrode voltages to mode amplitudes

We simulate local transport in a system of 28 calcium ions with 111 independently specified d.c. electrode voltages. The radiofrequency drive has a peak amplitude of 60 V at 40 MHz and the bias magnetic field is 8.5 mT. Six sets of voltage commands, quantised in steps of 2 mV, are applied at intervals of 0.56 μs. The first set is initially held constant. We allow 10 μs after the final update, giving a total of 12.8 μs from the first command. The nominal single-pole response time is 0.10 μs. This settling interval is common to all gates in the comparison.

We project the positions and velocities onto the modes at a common phase of the radiofrequency drive. To predict the state we use 80 integration steps per drive period. For the reference trajectory we repeat the calculation with 120 steps per period, using the same field model. The frequency shifts used in evaluating the gate are obtained from the slopes of the phases in a subsequent calculation of free motion over 150 μs (Appendix B). This interval is used in the numerical assessment only. The ions need not be left oscillating for a further 150 μs before the gate is applied.

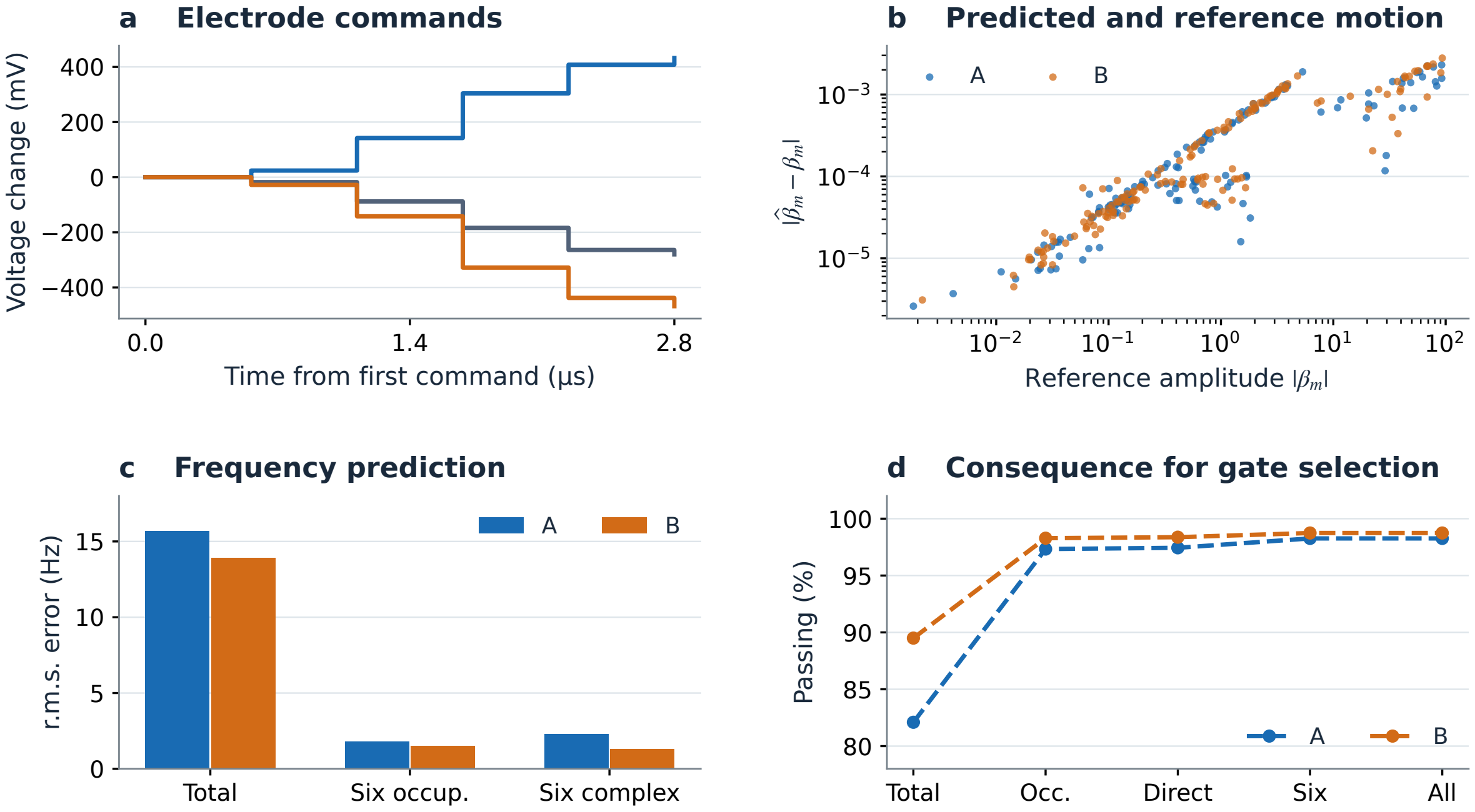

**Fig. 2. From a transport waveform to the choice of gate.** a, Changes in three electrode commands for one waveform in sample A. b, Complex prediction errors for the six selected modes and 48 waveforms. c, Prediction of the shift of mode 30 compared with the free phase slope. d, Passing fractions at $D = 20$ Hz using total occupation, six occupations, the latter with the direct phase term, six complex amplitudes with the coordinate correction, and all 84 amplitudes in the direct term. The two envelopes are available throughout d. Each centre has 64 test perturbations. Points are joined to guide the eye.

We shall use A and B to denote the two samples of perturbed transport waveforms described in Section V. The controller retains modes 7, 13, 28, 29, 30 and 32. All 84 modes contribute to the evaluation of the gate, with motion-dependent effective frequencies for modes 29, 30 and 32. Retaining the mode occupations separately already accounts for much of the improvement in Fig. 2d. Indeed, the r.m.s. error in predicting the phase slope for sample A is slightly smaller with the six occupations than with the corrected amplitudes. The effect of a prediction error on the gate depends on whether it changes the choice of command. In particular, resolving the occupations of the modes and retaining their phases serve different purposes (Appendix B).

## B. A common set of gates

In the comparison of frequency and timing adjustments, all four procedures use the same 150 μs pulse envelope at a given calibration setting. We allow eight values of $u$, namely −80, −40, −20, −10, 0, 10, 20 and 40 Hz, and nine delays from 5 to 165 ns in steps of 20 ns. The peak current per tone is limited to 1.6 A and the mean square current to 1.5 $A^2$. We first choose a common pair $(u_0, t_0)$ on a separate set of 48 development waveforms. The fixed gate retains this pair. We then allow $u$ alone, $t_{\mathrm{w}}$ alone or both quantities to vary from one arrival state to another. Even when only the frequency is varied, the choice can depend on all six complex amplitudes.

In this sense the adaptation is a form of feed-forward control. The information specific to a transport operation enters through the prescribed voltage waveform. The response of the electrodes and the frequency about which the corrections are made must also be known. An error in either quantity can persist even when the voltages are specified exactly.

### C. Selection and assessment

We count a case as passing if the average gate infidelity $\varepsilon$ does not exceed 0.1%. A passing fraction is the proportion of simulated cases satisfying this condition. It is quite distinct from the fidelity of an individual gate. We use equal numbers of cases at $c = -120, 0$ and $120$ Hz. The residual $\xi$ is uniformly distributed on $[-D, D]$. Independent errors are included in the frequency of mode 32 (±100 Hz), the microwave gain (±0.25%) and the starting time (±5 ns). The controller knows the ranges of the errors but has no knowledge of their particular realisations.

We use $D = 20$ Hz as a common reference for the gate and cooling calculations. For comparison, successive calibrations at five-minute intervals in a single-ion experiment indicated slow fluctuations of order ±20 Hz in a motional frequency of 1.85 MHz [14]. This observation gives an indication of scale only. It establishes neither the distribution of the residuals nor the precision attainable for mode 30 in the present system. We therefore vary $D$ independently of the calculated shift. At $D = 0$ the other perturbations are retained.

For each candidate we calculate a weighted sum of the largest and the mean predicted infidelities over 16 design points, with weights 0.75 and 0.25, respectively. We choose the candidate with the smallest value, retaining it in the statistics even if the predicted error exceeds the limit. The fixed gate is calibrated to maximise the passing fraction on the development waveforms. Using the same risk criterion for this calibration gives the same fixed gate at all three centres for $D = 20$ Hz (Appendix C).

Let $P_0$, $P_f$, $P_t$ and $P_{ft}$ denote the passing fractions for the fixed gate, frequency adjustment, timing adjustment and joint adjustment, respectively. In addition to the overall gain, $P_{ft} - P_0$, we are interested in the two differences

$$G_t = P_{ft} - P_f, \qquad G_f = P_{ft} - P_t. \tag{5}$$

For example, $G_t$ tells us how much is gained by choosing the starting time once the frequency can already be varied. Since the selection criterion differs from the subsequent pass or fail test, either difference can be negative.

## IV. Dependence of the preferred adjustment on the motional state

### A. Redistributing a given excitation

We begin with the simplest case in which a distinction can be made between the amount of excitation and its distribution. Let only modes 13 and 30 be coherently excited. Their frequencies are 2.0833 and 5.9758 MHz, respectively. If a fraction $x$ of a given coherent energy is in mode 30, the occupations are

$$|\beta_{13}|^2 = \frac{(1 - x)E_{\mathrm{coh}}}{hf_{13}}, \qquad |\beta_{30}|^2 = \frac{xE_{\mathrm{coh}}}{hf_{30}}. \tag{6}$$

Alternatively, for a fixed total occupation they are $(1 - x)N$ and $xN$. The distinction is appreciable. With $E_{\mathrm{coh}}/h = 40$ MHz, transferring all the energy from mode 13 to mode 30 reduces the total occupation from 19.20 to 6.69. We therefore carry out both comparisons. For each we use the same 16 pairs of phases at each of six values of $x$. The initial amplitudes are specified directly, so that the change of distribution can be studied independently of the particular voltage waveforms available to produce it.

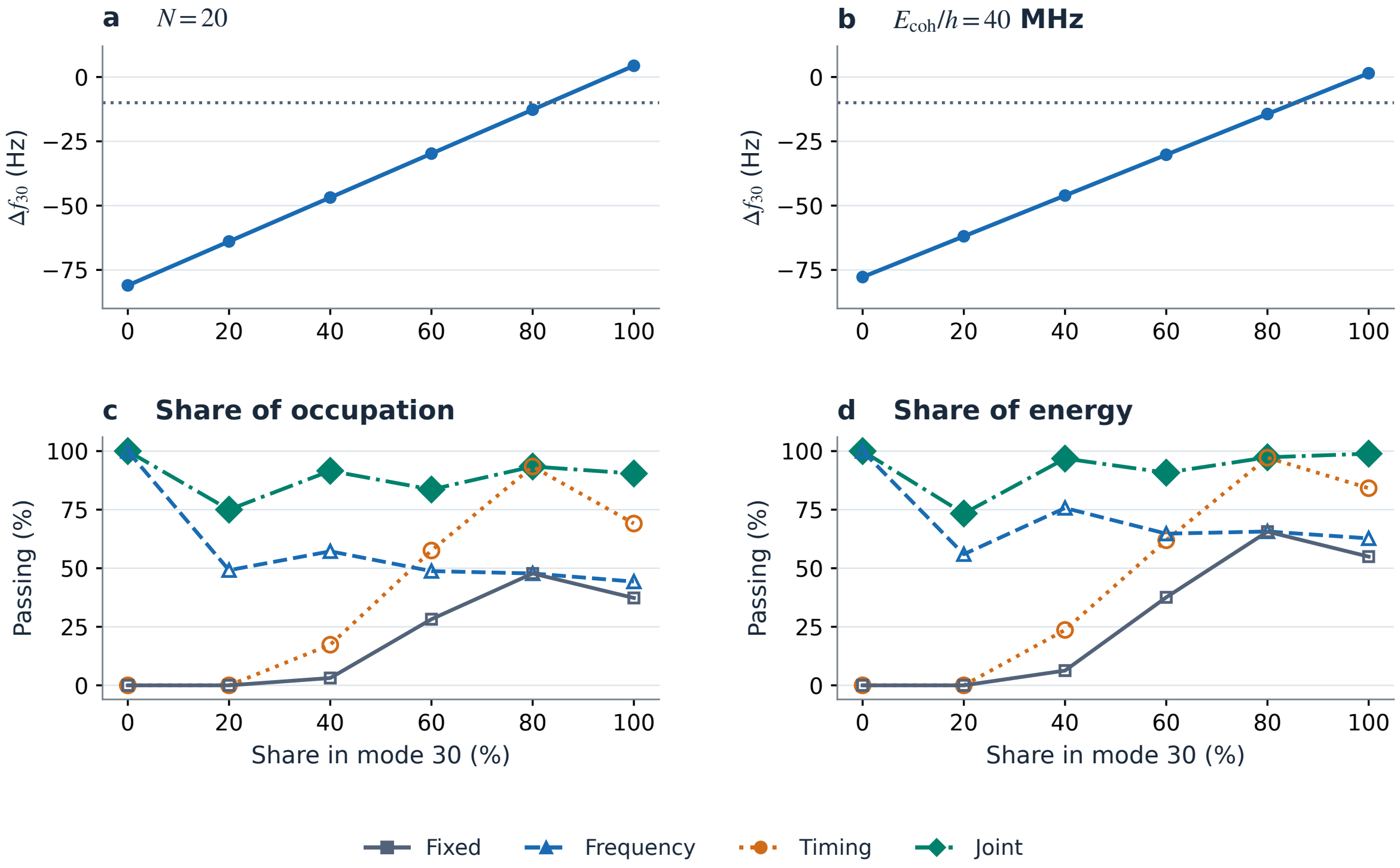

**Fig. 3. Redistribution of a fixed excitation between modes 13 and 30.** a,b, Mean shift of mode 30 from the free trajectories, at fixed total occupation and fixed harmonic energy, respectively. The dotted line is the correction of the calibrated gate. c,d, Proportion of cases satisfying the 0.1% error limit for the four procedures at $D = 20$ Hz. Each point includes 16 phase pairs and 1,024 perturbations at each of three calibration offsets. Coincident symbols denote equal or nearly equal passing fractions. The lines join the calculated points.

With all the energy in mode 13 the frequency of mode 30 is reduced by 77.78 Hz (Fig. 3b). The fixed gate fails in every case considered. Varying the starting time makes no difference to this result, whereas varying the frequency brings every case within the error limit. The opposite behaviour is observed when 80% of the same energy is transferred to mode 30. The shift is only −14.38 Hz, quite close to the −10 Hz correction already made in calibrating the gate. The passing fraction changes very little on adjusting the frequency, from 65.62% to 65.69%. On adjusting the starting time alone it increases to 97.20%, compared with 97.35% when both adjustments are made.

To establish whether the reduction in the total number of quanta accounts for this reversal, we repeat the calculation at constant occupation (Fig. 3c). With all 20 quanta in mode 13, frequency adjustment again suffices. With 16 in mode 30 and four in mode 13, the passing fractions for frequency and timing adjustment are 47.76% and 93.42%, respectively. Thus the reversal persists whichever of the two quantities is held constant.

The passing fraction varies non-monotonically with the energy distribution. At a share of 20% in Fig. 3d, even joint adjustment gives only 73.35%. The shift of −61.93 Hz lies between two widely separated corrections. At the other extreme, with all the energy in mode 30, timing alone gives 84.17% and joint adjustment gives 98.90%. The spacing of the available frequencies matters as well as the magnitude of the shift.

## B. Separating the effects of the two modes

It is instructive to vary the amplitudes of the two modes independently. We choose $A_{13} = 1$ or 3 and $A_{30} = 0.15$ or 1.2, leaving the four remaining amplitudes unchanged. For each choice we use the same 32 sets of phases. The first group, with the smaller value of each amplitude, gives 99.99% with the fixed gate. There is consequently little to be gained by making either adjustment.

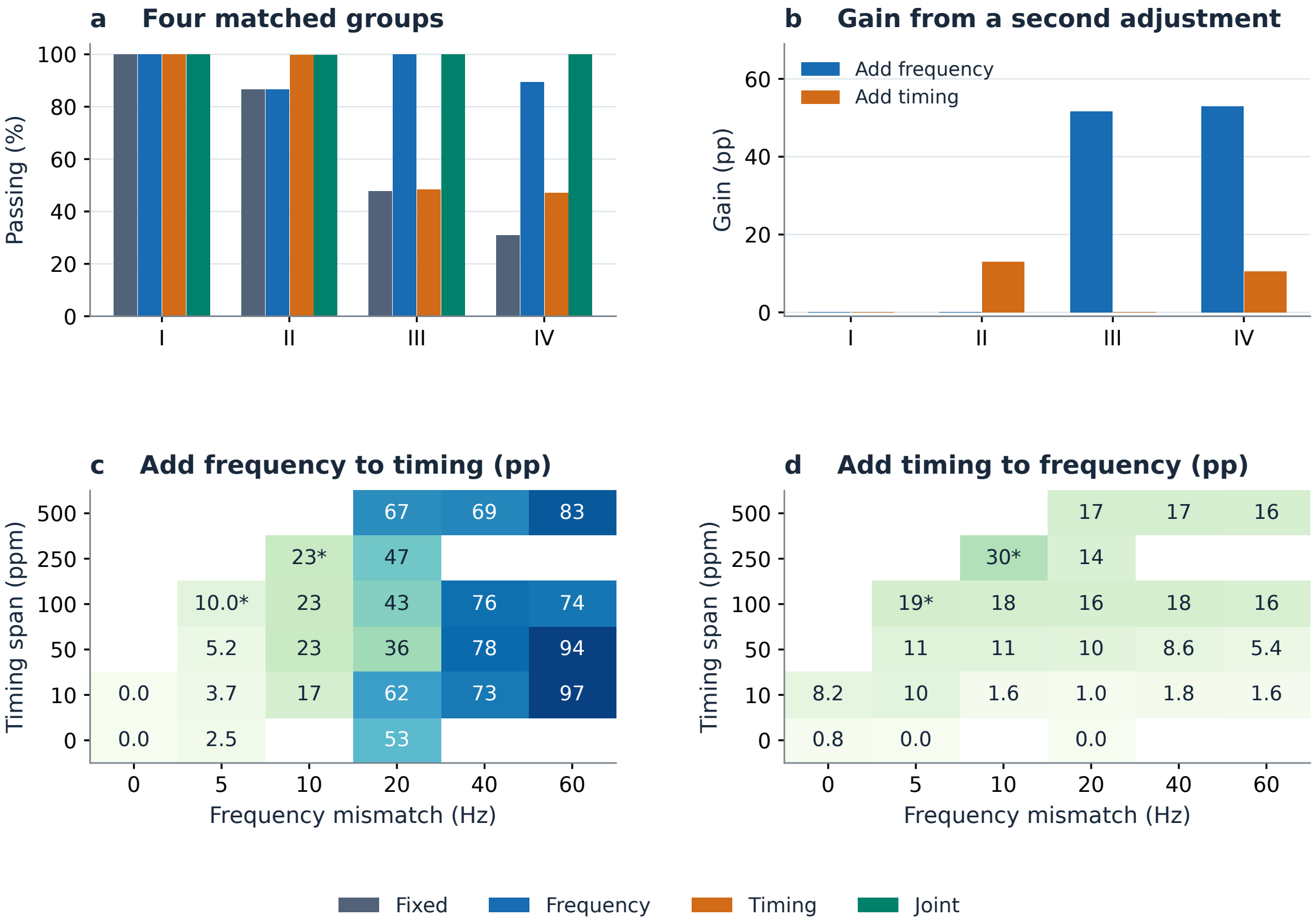

**Fig. 4. Frequency and timing adjustments for specified motional states.** a,b, Groups I–IV have $(A_{13}, A_{30}) = (1, 0.15), (1, 1.2), (3, 0.15), (3, 1.2)$, respectively. In a and b, the amplitudes of modes 7, 28, 29 and 32 are 15, 0.1, 0.5 and 0.3. All three shifts are checked by free propagation. c,d, Mean marginal gains in percentage points (pp) for 2,304 constructed states, using predicted shifts. Tick labels give lower bin edges. The last bins extend to 200 Hz and to all spans above 500 ppm. Blank cells contain no samples. An asterisk marks fewer than 16 states. All panels use $D = 20$ Hz.

On increasing $A_{30}$ alone, the mean shift changes by only 0.31 Hz, yet the passing fraction falls to 86.65%. Choosing the starting time restores it to 99.70%. On increasing $A_{13}$ alone, the shift changes from −5.16 to −37.56 Hz. The fixed gate now gives 47.79%, timing alone 48.40% and frequency adjustment 100%. Finally, with both amplitudes large, the four values in order are 30.91%, 89.49%, 47.06% and 99.99%. In this last group even after the frequency has been chosen there is a further gain of 10.50 percentage points from the choice of starting time.

We can make a further check on this interpretation without selecting any new gates. In group IV at $c = 0$, if the term in Eq. (2) is omitted but the shifts are retained, the passing fractions for the fixed gate and for timing alone coincide at 49.49% (Fig. 1c,d). The frequency-adjusted and jointly adjusted gates both give 100%. If instead only the direct term is retained, the original frequency correction is now detrimental. In particular, the passing fraction for the jointly adjusted gate falls to 18.70%. These calculations test which physical terms the selected gates rely upon. Subtracting their errors would give a misleading estimate of separate contributions to the total error.

### C. The additional gain from a second adjustment

To relate these results to the motion following transport, we characterise each arrival state by two quantities available before the gate is applied. The first is the difference between the predicted shift and the correction already made in calibration. The second is the range of predicted infidelities obtained by varying the starting time at the calibrated frequency. We define

$$X = |\widehat{\Delta f}_{30} - u_0|, \qquad Y = 10^6 \left\langle \max_j \hat{\varepsilon}_{cj} - \min_j \hat{\varepsilon}_{cj} \right\rangle_c. \tag{7}$$

Here $j$ runs over the nine delays, the additional errors are set to zero and the average is taken over the three centres. The range $Y$ is expressed in parts per million of infidelity. For comparison, the error limit is 1,000 parts per million.

Figures 4c and 4d show the gains of Eq. (5) as functions of these quantities. A large mismatch can leave considerable scope for frequency adjustment even when the variation with delay is small. Conversely, for a mismatch of 10–20 Hz and a timing span of 250–500 ppm, choosing the starting time after the frequency gives a mean gain of about 30 percentage points, albeit for a sparsely sampled group. Since the detuning itself affects the residual displacement, the two coordinates are correlated. The diagrams describe the calculated states and do not supply a pair of universal switching thresholds.

## V. Performance of adaptive entangling gates following ion transport

### A. Dependence on the transport waveform

We next locate the states produced by transport in the diagrams of Fig. 4. We use two samples, A and B, of 24 perturbed voltage waveforms each. Both are drawn from the same distribution, with independent random seeds and eight waveforms at each of three initial positions. A further 24 waveforms are generated with smaller perturbations and repeated with a slower electrode response. We refer to these last two sets as the ordinary and slower-response samples. We make no selection on the basis of the final excitation. Unlike the constructed states in Section IV, each of these states is obtained by propagating the ions under a specified voltage waveform.

For each waveform we use the same 320 perturbations at each of the three calibration settings for all four procedures and for the preparation study in Section VI. Thus the comparison for A and B comprises 46,080 paired evaluations at each value of the residual half-width. There are 48 distinct waveforms in this comparison. The perturbations sample the uncertainty for each waveform (Appendix C).

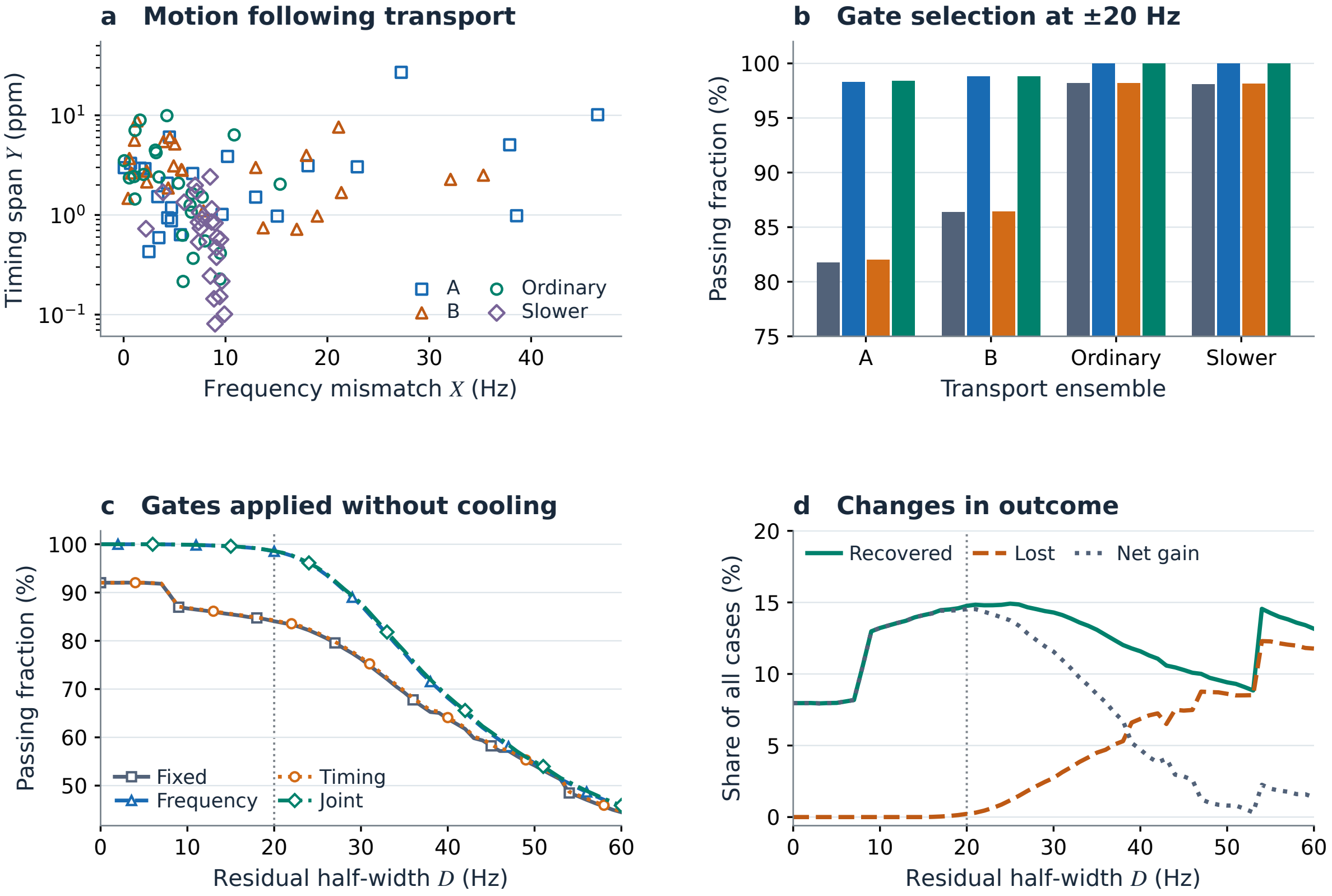

**Fig. 5. Adaptive gate selection following ion transport.** a, The 96 arrival states in the coordinates of Eq. (7). b, Passing fractions at $D = 20$ Hz. Bars in each group follow the order and colours of the key in c. The ordinate starts at 75%. c, Equally weighted mean over A and B for each procedure. Curves for frequency and joint adjustment almost coincide, as do those for fixed and timing-only control. d, The percentages of all cases which pass only with joint adjustment (recovered) or only with the fixed gate (lost). Their difference gives the net gain in percentage points. Dotted vertical lines mark 20 Hz. The envelope is common to the four procedures at each calibration setting and half-width.

The median ranges of infidelity obtained by varying the starting time are 2.35 and 2.78 ppm in A and B, respectively. Even the largest range is only 27.01 ppm (Fig. 5a). The states for which timing gave a substantial additional gain in Fig. 4d are consequently poorly represented amongst these transport waveforms. The mismatch in frequency, on the other hand, extends to several times the spacing of the finer frequency settings.

At $D = 20$ Hz, 84.06% of cases in A and B satisfy the error limit with the calibrated fixed gate. The corresponding fractions are 98.54% on varying the frequency, 84.22% on varying the starting time and 98.59% on varying both. Of the gain of 14.54 percentage points, 14.48 points are thus obtained by adjusting the frequency alone. The joint gains in the ordinary and slower-response samples are 1.79 and 1.90 points, respectively.

The distinction between the number of parameters adjusted and the information required to adjust them is important here. A single frequency correction depends on the excitation of several modes through Eq. (3). With only modes 29, 30 and 32 retained in the separate test of Appendix B, fewer than 78% of cases pass in either A or B.

### B. Sensitivity to the residual frequency uncertainty

A comparison of the mean passing fractions alone conceals the extent to which a change of command can be detrimental for some realisations of the perturbations. At $D = 20$ Hz, 14.76% of all cases in A and B are brought within the error limit by joint adjustment, whilst 0.22% cease to satisfy it (Fig. 5d). At 60 Hz the corresponding fractions are 13.16% and 11.78%. Thus the small net gain at 60 Hz arises largely from an increase in the number of cases lost. The predicted shift still contains information, but the unknown residual can be comparable to the correction.

The fixed gate is calibrated for a given range of uncertainty. For example, as $D$ increases from 53 to 54 Hz, the calibrated correction at the lowest frequency centre changes from −20 to +10 Hz. The fractions recovered and lost both increase abruptly. This illustrates how a change in the reference command can give rise to structure in the two curves even though the physical distribution of the residual varies continuously. An independent integration over the residual, extended to 400 Hz, is given in Appendix D. The small gains at large uncertainty depend on the calibration procedure.

## VI. Cooling requirements and local execution time

### A. Preparation of the motional state

Samples A and B illustrate a practical consequence of the distinction between the fidelity of a gate and the fraction of cases attaining it. A passing fraction of 98.59% represents an appreciable improvement over the fixed gate. It is nevertheless insufficient if at least 99% of cases are required to attain an average gate fidelity of 99.9%. We now impose this requirement separately on each ensemble and allow a period of free evolution or cooling before the gate. The time required to complete the local operation is

$$T_{\text{loc}} = T_{\text{transport}} + T_{\text{cool}} + T_{\text{wait}} + T_{\text{control}}^{\text{serial}} + T. \tag{8}$$

The transport time includes settling and is 12.8 μs. The pulse duration is 150 μs. Waiting includes the fine adjustment of the starting time. Only the part of the control time which cannot be overlapped with other operations contributes to Eq. (8). We initially set this term to zero for both procedures and determine how much additional delay the adaptive procedure can accommodate.

Both procedures have access to the same two envelopes, eight frequency corrections and nine starting times for each preparation. In addition to immediate application, we allow a wait or a cooling interval of 20, 50, 100, 200, 431 or 800 μs. Cooling reduces the coherent occupation exponentially with a time constant of 100 μs in the principal calculation (Appendix F).

The reference is allowed to use the initial position and the known frequency centre. Within each such group it may mix different actions with probabilities optimised using the evaluated passing fractions. We minimise the incidence of cooling and the mean local time separately. This gives the reference the benefit of knowing the performance of each action for the ensemble under consideration.

## B. Selection of the preparation interval

For each waveform and centre we first choose the gate with the smallest maximum predicted infidelity for each preparation. We then take the shortest option for which this maximum does not exceed 0.095%. The difference from the 0.1% test limit provides a margin for prediction errors. All decisions are made before the perturbations are revealed. In contrast to Fig. 5, selection here allows either envelope and gives priority to the largest predicted error. The uncooled fractions in the two comparisons can therefore differ slightly.

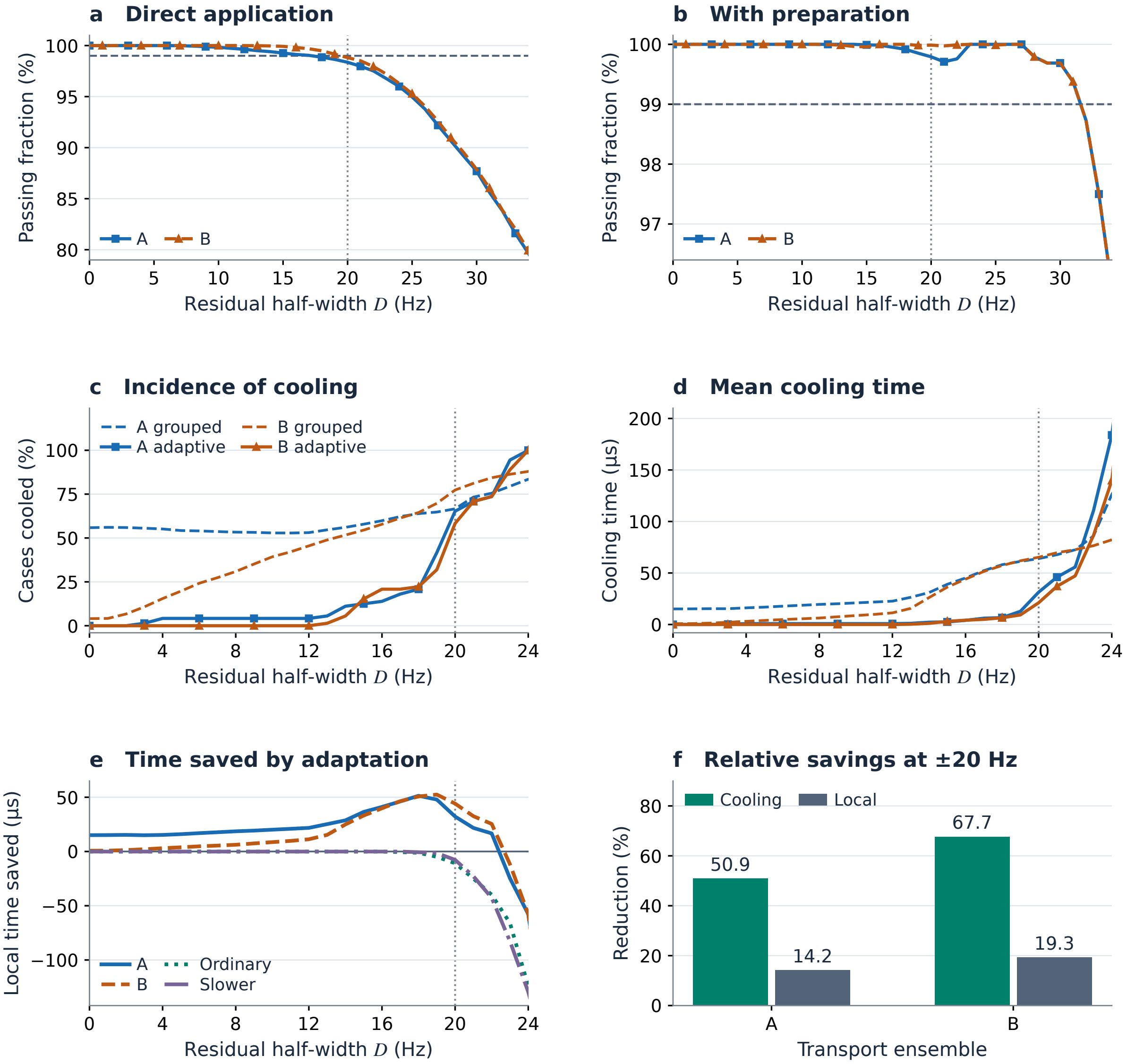

**Fig. 6. Cooling and time required for an entangling operation.** a,b, Passing fractions for the adaptive procedure with immediate application and with preparation allowed. The dashed horizontal lines denote the 99% requirement. c, Incidence of cooling compared with the minimum achievable by the grouped reference. d, Mean cooling time, including zero durations, compared with that of the fastest grouped reference. The key in c applies also to d. e, Mean local time for the fastest grouped reference less that for adaptive control, before additional control latency. f, Reductions relative to that reference at $D = 20$ Hz. Panels c–e show the range around the change in sign of the time saving. Results are evaluated at 1 Hz intervals. The dotted vertical lines mark 20 Hz.

## C. Cooling time and frequency of cooling

At $D = 20$ Hz, direct application of the gate selected in Section VI B gives passing fractions of 98.36% and 98.82% in A and B. Allowing free evolution alone increases these to only 98.39% and 98.82%, respectively. With cooling available, the fractions increase to 99.79% and 99.99%. The fastest grouped reference attains 99% in each sample (Table I).

There are two ways in which the time spent cooling can be reduced. Cooling may be omitted for some arrivals, or a shorter interval may suffice for those which require it. The difference is particularly apparent in A. The smallest fraction of operations requiring cooling for the grouped reference is 66.62%, compared with 65.28% for adaptive control. In B the corresponding figures are 77.35% and 58.33%. A comparison of these fractions alone would suggest little advantage in A.

The grouped reference which minimises the mean local time cools on every occasion in both samples. Its mean cooling times are 63.94 and 65.32 μs. Adaptive selection reduces these to 31.39 and 21.11 μs, respectively, averaged over all arrivals. The reductions are 50.9% and 67.7%. Including transport, waiting and the gate itself, the mean times decrease from 226.76 to 194.55 μs in A and from 228.13 to 184.00 μs in B. The corresponding relative reductions are 14.2% and 19.3% (Fig. 6f). An additional serial delay of 32.20 or 44.14 μs, respectively, would exhaust the saving. Differences and ratios are calculated before rounding.

**Table I. Mean times at a residual half-width of 20 Hz.** The grouped reference minimises local time. Each entry includes operations for which no cooling is applied. A positive difference denotes a saving before additional control latency.

| Ensemble | Passing (%) | | Cooling (μs) | | Local time (μs) | | Saved (μs) |
| --- | --- | --- | --- | --- | --- | --- | --- |
| | Group | Adapt. | Group | Adapt. | Group | Adapt. | |
| A | 99.00 | 99.79 | 63.94 | 31.39 | 226.76 | 194.55 | 32.20 |
| B | 99.00 | 99.99 | 65.32 | 21.11 | 228.13 | 184.00 | 44.14 |
| Ordinary | 99.00 | 100.00 | 4.49 | 15.28 | 167.32 | 178.15 | −10.83 |
| Slower | 99.80 | 100.00 | 0.00 | 7.64 | 162.81 | 170.52 | −7.72 |

## D. Dependence on the accuracy of the frequency prediction

For immediate application the 99% requirement is satisfied up to and including 17 Hz in A and 19 Hz in B (Fig. 6a). At 10 Hz the corresponding fractions are 99.84% and 100%. The more conservative preparation rule nevertheless calls for cooling on 4.17% of occasions in A. In B it dispenses with cooling altogether.

The time saving is greatest at 18 Hz in A and 19 Hz in B, where it reaches 51.36 and 52.46 μs, respectively. At smaller uncertainties the grouped reference itself requires less cooling. At larger uncertainties an increasing number of predicted states require long cooling intervals to meet the design limit. From 22 to 23 Hz the number of choices involving at least 200 μs of cooling rises from 4 to 27 in A and from 1 to 19 in B, out of 72 choices in each sample. The time savings of 16.66 and 25.43 μs become time penalties of 24.70 and 11.73 μs, respectively.

Both procedures continue to meet the requirement from 23 to 31 Hz. From 32 to 60 Hz no mixture of the available grouped actions meets it. A time saving at equal coverage cannot then be assigned. The limits of these intervals depend on the available preparations and on the margin adopted in making the selection (Appendix F).

# VII. Discussion and conclusions

For a given final trapping potential it is natural to characterise transport by the amount of motional energy imparted to the ions. The comparison in Fig. 3 shows why this quantity alone is insufficient to specify the conditions for a subsequent entangling operation. With the energy in mode 13, the most effective adjustment is to the frequency of the force acting principally on mode 30. With four fifths of the same energy in mode 30, the principal advantage is obtained by changing the time at which the force is applied. This reversal occurs also at constant total coherent occupation.

The origin of the reversal lies in the different ways in which the motions of the ions enter the spin evolution. The phase in Eq. (2) is determined by the component of the initial displacement perpendicular to the residual separation of the spin-dependent trajectories. The change in curvature experienced by a mode, on the other hand, depends on the motion in other modes even when the force couples only weakly to them. A small residual displacement in a particular mode can therefore make its phase unimportant without making its occupation unimportant.

These observations have a bearing on the information required for control. For the transport waveforms in A and B, almost the entire increase in the passing fraction can be obtained by varying a single frequency. To predict that frequency it is necessary to account for motion well away from the driven sideband. For other distributions a substantial sensitivity to the starting time remains even after adjustment of the frequency. The benefit of predicting a phase thus depends on the state produced by transport and on the gate to be applied.

The distinction can be quantified without changing the pulse library. In the comparison of Fig. 2d, using the total coherent occupation gives passing fractions of 82.10% and 89.50% in A and B. Resolving the occupations of six modes raises these to 97.33% and 98.29%, respectively. Retaining the complex amplitudes of the same modes gives 98.26% and 98.74%. For these waveforms most of the useful information is therefore contained in the distribution of the excitation amongst the modes. The comparatively small further improvement from knowledge of the phases is consistent with the small timing spans in Fig. 5a.

The results also suggest a means of assessing the accuracy required of the transport itself. A change of voltage waveform which reduces the occupation of a mode with a large frequency shift per quantum may have a greater effect on gate performance than a larger reduction in total energy elsewhere. Conversely, where the shift is predictable, changing the drive frequency may allow the operation to proceed with less cooling. The relevant comparison is the time required to attain a specified gate fidelity under the available current and timing constraints.

There is correspondingly little incentive to incur the cost of adaptation for some transport operations. In the ordinary and slower-response samples the reference already performs well. At 20 Hz the preparation rule increases the mean local time by 10.83 and 7.72 μs, respectively. Neither sample gives a time saving at any comparable point in the scan. The possibility of retaining the calibrated command is therefore important when deciding how much information to acquire and process.

## Scope of the calculation

The motional amplitudes used for gate selection are predictions conditional on a specified field model and electrode response. Finer integration of the same equations tests numerical convergence. An experimental implementation would additionally require calibration of the transfer from the electrode commands to the local potential, of the microwave coupling and of the slowly varying part of the mode frequencies. An unobserved change in the potential need not produce the same error as an independent offset of a single frequency.

In evaluating the gate we use effective frequencies obtained from free evolution. The agreement with the perturbative prediction for the states of Fig. 3 supports the interpretation of the reversal. It does not establish that these frequencies remain constant under a strong spin-dependent force. In particular, the phase slope of an excited mode and its response to an additional weak force can differ (Appendix B). A measurement of both quantities for the same prepared motion would provide a direct experimental test of this approximation.

The cooling calculation describes a local operation. The absolute times depend on the assumed cooling law, and the time available for control depends on how much of the calculation can be completed before transport ends. The voltage commands are generally available in advance. This makes it possible to calculate a set of corrections for several calibration settings and to defer only the choice amongst them. The timing of a restricted calculation in Appendix F illustrates one part of this procedure. The full latency remains to be established.

A further consideration is that the final displacement from one gate contributes to the initial condition for the next. Its phase can give rise to either an increase or a decrease in the displacement after a sequence of gates (Appendix E). The local savings in Fig. 6 cannot therefore be extrapolated in direct proportion to the number of gates in a circuit.

In conclusion, the voltage waveforms which transport the ions provide information about both the phase of their subsequent motion and the change in the frequencies through which they interact. The distribution of a given motional energy can determine which of these effects is more important for an entangling gate. By using this information to select the drive frequency and the starting time, we find that the same fidelity requirement can, for the two perturbed ensembles studied here, be met with appreciably less cooling. This provides a quantitative connection between the accuracy with which the motional state is prepared and the accuracy with which its effect on a quantum operation can be predicted.

## Use of generative AI

ChatGPT (OpenAI) was used to assist with the structuring, drafting and editing of the manuscript, the preparation of figures from simulation results.

# Appendix A. Gate model and current normalisation

## 1. Spin-dependent force

We use two microwave tones, symmetrically disposed about the qubit frequency. In the rotating frame of the qubits and in the interaction picture of the harmonic motion, a convenient convention for a fixed spin axis is

$$H_I(t)/\hbar = i \sum_{s,m} |s\rangle\langle s| \left[ g_{sm}(t) a_m^\dagger - g_{sm}^*(t) a_m \right]. \tag{9}$$

Here $s = (s_1, s_2)$, with $s_i = \pm 1$, labels the four eigenstates of the two spin operators along the force axis. The complex force $g_{sm}$ is the sum of the two mode couplings weighted by $s_i$. Each coupling is obtained by projecting the field gradient at the ion onto the mode, including its zero-point amplitude and the phase evolution of the drive. In decomposing the real oscillating field into rotating components we include a factor of one half for each frequency component. The current quoted is the peak current of a single tone.

The envelope is represented by 40 segments with 14-bit amplitude quantisation. Both current tests allow for a positive gain error of 0.25%. For two equal tones of peak amplitude $I(t)$ the sum of their cycle-averaged squared currents is $I^2(t)$. The mean square limit is applied over the gate. The duration of 150 μs is a comparison point at which the pulse library contains admissible gates. It has not been optimised for speed. Translating either current limit into electrical power would require the impedance and losses of the drive circuit.

## 2. Reduction to the spin channel

For a given spin component the displacement and geometrical phase are

$$\alpha_{sm}(t) = \int_0^t g_{sm}(t')\,dt', \qquad \Phi_s = \sum_m \mathrm{Im} \int_0^T \alpha_{sm}^*(t) g_{sm}(t)\,dt. \tag{10}$$

For a pair of components $s, s'$ put $z_m = \alpha_{sm}(T) - \alpha_{s'm}(T)$. On tracing out a displaced thermal state, the characteristic function multiplying the spin coherence for mode $m$ is

$$C_m(z_m) = \exp\left[ -(\bar{n}_m + 1/2)|z_m|^2 + 2i\,\mathrm{Im}(z_m \beta_m^*) \right]. \tag{11}$$

The displacement here is that at the start of the gate. Multiplying these factors over the modes retains both the loss of coherence and the coherent phase. We take $\bar{n}_m = 0.5$ initially and include heating of mode 30 at 10 quanta per second through the time integral of the squared branch separation. The calculation also retains the residual carrier rotation and a fixed spin-axis error of 0.01 rad per ion. The latter gives the factor $\cos^2(0.01)$ in the two-spin projection onto the target axis.

### 3. Error measure and numerical checks

For the spin channel $\mathcal{E}$, we evaluate the entanglement fidelity $F_e$ after removal of the ideal maximally entangling XX operation. In our convention the target is $U=\exp(-i\pi X_1X_2/4)$. If $K_l$ are Kraus operators of the spin channel, the equivalent expressions are

$$F_e=\tfrac{1}{16}\sum_l|\mathrm{Tr}(U^\dagger K_l)|^2, \qquad \varepsilon=1-\tfrac{4F_e+1}{5}. \tag{12}$$

We use the average fidelity relation for dimension four [15]. The operators $X_1$ and $X_2$ are Pauli operators on the two ions. The numerical calculation uses the four diagonal and six distinct off-diagonal spin terms directly. This avoids truncating 84 individual oscillator bases. It also makes it possible to remove just the imaginary exponent in Eq. (11) for the diagnostic in Fig. 1, leaving the thermal attenuation unaltered.

For the three frequencies which vary with motion we tabulate the force integrals at 20 Hz intervals and use local six-point interpolation. At 24 test combinations of frequency offsets for the 150 μs pulse, the largest absolute discrepancy in infidelity from direct evaluation of the same integrals over the four depths tested was below $6\times10^{-13}$. This comparison checks interpolation and the implementation of the spin trace. It does not bound the physical error in describing a driven anharmonic system by constant effective frequencies.

## Appendix B. Motional frequencies and their prediction

### 1. Choice of modes

Mode numbers start at zero. For modes 7, 13, 28, 29, 30 and 32, in this order, the small-amplitude frequencies in MHz and the corresponding coefficients for the shift of mode 30 in Hz per quantum are

$$f_m/(\mathrm{MHz})=(1.20572,\ 2.08326,\ 5.40290,\ 5.54415,\ 5.97580,\ 6.12934), \tag{13}$$

$$\chi_{30,m}/\mathrm{Hz}=(-0.00431,\ -4.04973,\ -0.47149,\ -0.44356,\ 0.21866,\ -0.39534). \tag{14}$$

The first coefficient is small, but mode 7 can be occupied rather strongly. Conversely, only a few quanta in mode 13 suffice to give a shift comparable with the spacing of the finer frequency settings. With $N=20$ in mode 13 the leading term gives −80.99 Hz, close to the −81.01 Hz obtained by propagation. A predictor restricted to the three modes for which effective frequencies are used misses this contribution. Indeed, retaining only modes 29, 30 and 32 in the 64-point test at 20 Hz gives 75.24% in A and 77.08% in B. The loss is appreciable even in comparison with the calibrated fixed gate.

## 2. Nonlinear coordinates and reference trajectories

We expand the potential about the periodic orbit of the crystal and project the higher derivatives of the trap and Coulomb potentials onto the linear modes. In the normal form the terms proportional to products of actions include the direct fourth-order terms and the second-order contribution of the third-order terms. We use 32 nodes over the radiofrequency period for the coefficients in Eq. (14). The inverse change of coordinates at arrival is retained through second order. Schematically, with $b$ the vector of amplitudes and their conjugates,

$$\tilde{\beta}_m = \beta_m + \sum_{ij} Q_{mij} b_i b_j. \tag{15}$$

The coordinates refer to a particular phase of the radiofrequency drive. A change of phase convention must be applied to the transformation and to the initial amplitudes together.

For the reference shifts we propagate the freely oscillating crystal with 60 steps per radiofrequency period, sampling at 0.5 μs intervals. We fit the unwrapped phase relative to weak motion over the gate duration. If the target mode has zero amplitude, its phase is undefined. We then add and subtract a displacement of 0.02 in that mode and follow the phase of the difference between the trajectories. This weak-probe frequency describes the response to a small additional displacement. In an anharmonic oscillator it can differ from the rate of rotation of the centre of an existing excitation.

For the 192 states in Fig. 3 the r.m.s. difference between the predicted and propagated shifts of mode 30 is 0.034 Hz. Only that shift is replaced in assessing these states. For the 128 states in Fig. 4a,b all three shifts are replaced and the corresponding error for mode 30 is 0.054 Hz. For four phase sets at each of 36 further amplitude combinations the value is 0.096 Hz. In a separate set of 24 mixed states discrepancies reach about 2.10 Hz. Repeating six of these calculations with 80 steps per period changes the shift of mode 30 by at most 0.013 Hz.

## 3. Accuracy of the information used for selection

For A and B the r.m.s. errors in Hz against the free phase slope are 15.69 and 13.92 for a fit to total occupation, 1.78 and 1.52 for the six separate occupations and 2.28 and 1.31 for the corrected amplitudes. Against the weak probe, the last pair becomes 0.42 and 0.29 Hz. In the independent integration of Appendix D at 20 Hz we can introduce the two uses of phase separately. The passing fraction averaged over A and B is 97.89% with six occupations. It becomes 98.01% with the direct phase term alone added, 98.49% with the coordinate correction alone added and 98.61% with both. All four selections use at most six modes. In the separate sampled comparison in Fig. 2d, extending the direct term from six to 84 modes gives the same passing fractions to two decimal places. The six are a useful subset for these samples. Their minimality has not been established.

# Appendix C. Controls, calibration and paired comparisons

## 1. Transport samples

The voltage paths use quintic interpolation with deformations and voltage perturbations. The nominal perturbation scale is 2.5 mV in the ordinary sample and 3.8 mV in A and B, with an additional 1.6 mV scale at intermediate nodes in the latter samples. These are variations of the prescribed waveforms, known to the predictor. They must be distinguished from unknown voltage noise. The response time is changed to 0.25 μs for the slower-response calculation with the ordinary commands unchanged.

The imposed slew limit is 10 V per μs. A barrier estimate at the command nodes is required to be at least 20 meV. This check does not establish a continuous lower bound during transport. A preliminary larger perturbation scale gave excursions of 3.12 μm outside the 3 μm range of the local field check. We reduced the scale for the entire sample before using gate performance as an outcome.

## 2. Fixed and adjustable quantities

We minimise the fraction of failures on the development set plus 0.001 times the mean infidelity normalised to the error limit. At $D = 20$ Hz the calibrated correction is −10 Hz at each centre, with delays of 125, 25 and 125 ns in order of increasing centre. The same envelope is selected at all three. Recalibrating with the weighted risk of Section III gives the same choices. The design points for adaptive selection comprise both signs of $0.85D$ for the target residual and the extrema of the other three errors in all combinations. Evaluation uses separate, scrambled Sobol points, paired across procedures.

The fixed gate in Fig. 5 includes the known centre correction. Allowing a choice of two envelopes for joint adjustment doubles the number of candidates from 72 to 144 and leaves the passing fraction for A and B unchanged at 20 Hz with the weighted criterion. In Section VI both the grouped reference and the adaptive procedure have 144 candidates for each of 13 preparations, or 1,872 actions in all.

## 3. Sampling variation

The 320 perturbations at each centre comprise three independently scrambled Sobol sets of 64, 128 and 128 points. We scale the same points to each half-width and retain the pairing across gates. We compute the net gain by subtracting the fraction lost from the fraction recovered, both with respect to all cases. In A and B together the corresponding counts at 20 Hz are 6,801 and 103 out of 46,080.

In the separate 64-point test of Fig. 2 the joint gains at the three starting positions are 3.52, 33.20 and 12.70 percentage points in A and 12.96, 4.82 and 18.82 in B. Resampling complete waveforms within starting positions 5,000 times gives paired 95% percentile intervals of 7.88–25.80 and 5.51–20.40 points, respectively. These intervals describe waveform variability within the simulated ensembles. Counting each perturbation as an independent transport would understate this variation.

# Appendix D. Extent of the scans and uncertainty in the state

## 1. Mode pairs, amplitudes and phases

For each of the 15 pairs amongst the six selected modes we consider $N = 5$ and 20 and $E_{\mathrm{coh}}/h = 10$ and 40 MHz. With six shares and 16 phase sets this gives 2,880 records for each type of constraint, including repeated end points. The independent sweeps of the six amplitudes start at zero and extend to 90, 4.5, 8, 10, 8 and 9, respectively, with the others fixed at their corresponding entries in $(15, 1, 0.1, 0.5, 0.15, 0.4)$. The phase of each mode is varied in steps of 5° with four sets of phases for the remaining modes and two amplitude backgrounds.

For the second background, $(15, 2, 0.7, 2, 1.2, 5.5)$, rotating mode 30 through a complete cycle changes the fixed-gate passing fraction by 21.32 points on average at 20 Hz, with a mean frequency range of only 0.030 Hz. Rotating mode 13 gives 1.17 points and 0.366 Hz. The first background gives no change in the passing fraction on rotating either mode. An error may vary with phase without crossing the chosen limit.

In Fig. 4c,d we take $A_{13}$ from $(0.1, 1, 2, 3, 3.8, 4.5)$ and $A_{32}$ from $(0.3, 1, 2, 4, 6, 8)$, with two values of $A_{30}$ and 32 common phase sets. Across all scans, including the 96 transport records, the 15,744 entries correspond to 13,792 distinct complex vectors. The relative numbers of entries in different scans have no probabilistic significance.

## 2. Residual frequency, phase and amplitude errors

As a separate check, we allow a choice of either pulse envelope for the adaptive gate. At each integer $D$ from 0 to 400 Hz we determine the interval of residual frequencies passing the error test for a candidate by locating its threshold crossings. The overlap with $[-D, D]$ divided by $2D$ gives the conditional passing probability. At zero we evaluate the point itself. We check the single-interval assumption against the sampled decisions and average over two sets of 256 points for the remaining perturbations. Intersecting the two passing intervals gives the fraction common to both procedures.

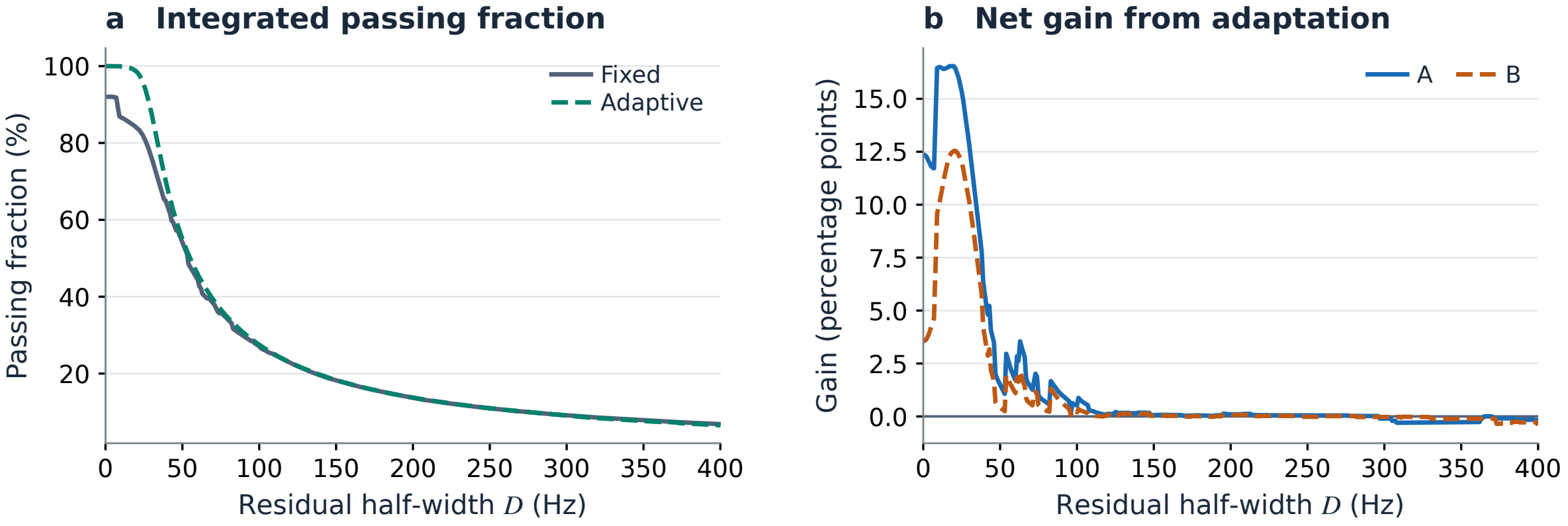

**Fig. D1. Extension of the frequency scan.** a, Mean of the two ensembles A and B with the residual integrated conditionally on the other errors. b, Difference for each ensemble separately. The calibration and discrete frequency choices affect the positions of small changes in sign. These curves use conditional integration in place of the direct sampling in Fig. 5.

At 20 Hz the mean passing fraction increases from 84.07% to 98.61%. At 70 Hz, 18.71% of all cases are recovered and 17.73% lost. At 297 Hz the gains are −0.103 and −0.025 percentage points in A and B. In a separate test at 20 Hz, independent errors of up to 10% in amplitude and 30° in phase in the inputs to the selection reduce the integrated passing fraction from 98.61% to 98.35%. Starting-time jitter instead changes the phase actually encountered by the gate.

# Appendix E. Motion retained between successive gates

A residual displacement at the end of an operation becomes part of the initial displacement for the next. For example, for a given spin branch and a constant effective frequency, successive displacements expressed in a common frame at the end of each pulse obey a recurrence of the form

$$b_{m,j+1} = e^{-2\pi i f_m^{\mathrm{eff}} T} b_{m,j} + d_{m,j}, \tag{16}$$

where $d_{m,j}$ is the displacement due to the force during pulse $j$, expressed in the same frame. Even if the pulses are identical, their contributions to the final displacement can add or partially cancel. The spin phase and the thermal contribution also have to be propagated when computing the error of a sequence.

We repeat the same XX gate four times without gaps, resetting the drive phase and retaining the same perturbations and effective frequencies. For A at 20 Hz we require the first error to be at most 0.1% and the cumulative error at each subsequent prefix to be at most 0.4%. With the first-gate choice, the fractions satisfying all tests up to the respective prefixes are 98.26%, 98.26%, 98.26% and 97.94%. Tightening the last three limits to 0.3% reduces the final fraction to 52.73%. Choosing the command with all four prefixes in view gives 52.84% in the latter test. These are cumulative tests of repeated operations. They do not give a failure probability per gate for an arbitrary circuit.

# Appendix F. Cooling and control costs

## 1. Preparation model

In addition to the short delays used for gate selection, we allow a preparation time $t$ of 0, 20, 50, 100, 200, 431 or 800 μs. During a wait the amplitudes rotate freely. For cooling with time constant $\tau$, we use

$$r = e^{-t/\tau}, \qquad |\beta_m(t)| = \sqrt{r}|\beta_m(0)|, \qquad \bar{n}_m(t) = 0.1 + 0.4r. \tag{17}$$

The motion-induced shift scales as $r$. Its contribution to the accumulated phase during cooling is obtained by integrating its instantaneous value, giving a phase advance of magnitude $2\pi|\Delta f_m(0)|\tau(1 - r)$ for the shifted modes. The residual offset is kept separate. This model omits stochastic recoil, switching of the cooling light and slow changes in the potential.

Within a preparation option the controller first minimises the worst predicted error, breaking ties by the mean. It then chooses the shortest option meeting the design limit. If none qualifies, it takes the lowest-risk alternative and retains the result in the evaluation. The design margin therefore affects both the time and the frequency of cooling.

## 2. Optimisation of the grouped reference

Let $w_g$ be the weight of an initial-position and frequency group, $x_{ga}$ the probability of applying action $a$ in that group and $p_{ga}$ its passing fraction, averaged over the waveforms and perturbations in the group. We minimise

$$\sum_{g,a} w_g x_{ga} C_a, \qquad \sum_a x_{ga} = 1, \quad x_{ga} \geq 0, \quad \sum_{g,a} w_g x_{ga} p_{ga} \geq 0.99. \tag{18}$$

We take $C_a$ to be the indicator of cooling for Fig. 6c and the local time for Figs. 6d–f. The nine groups, comprising three initial positions and three frequency centres, are equally weighted. The optimisation is performed separately for each ensemble and half-width. Its constraint applies to the ensemble average. A particular waveform need not attain 99% coverage. Since the evaluated fractions enter the optimisation directly, this is a favourable bound for a controller with access to the group labels alone.

## 3. Sensitivity to the preparation rule

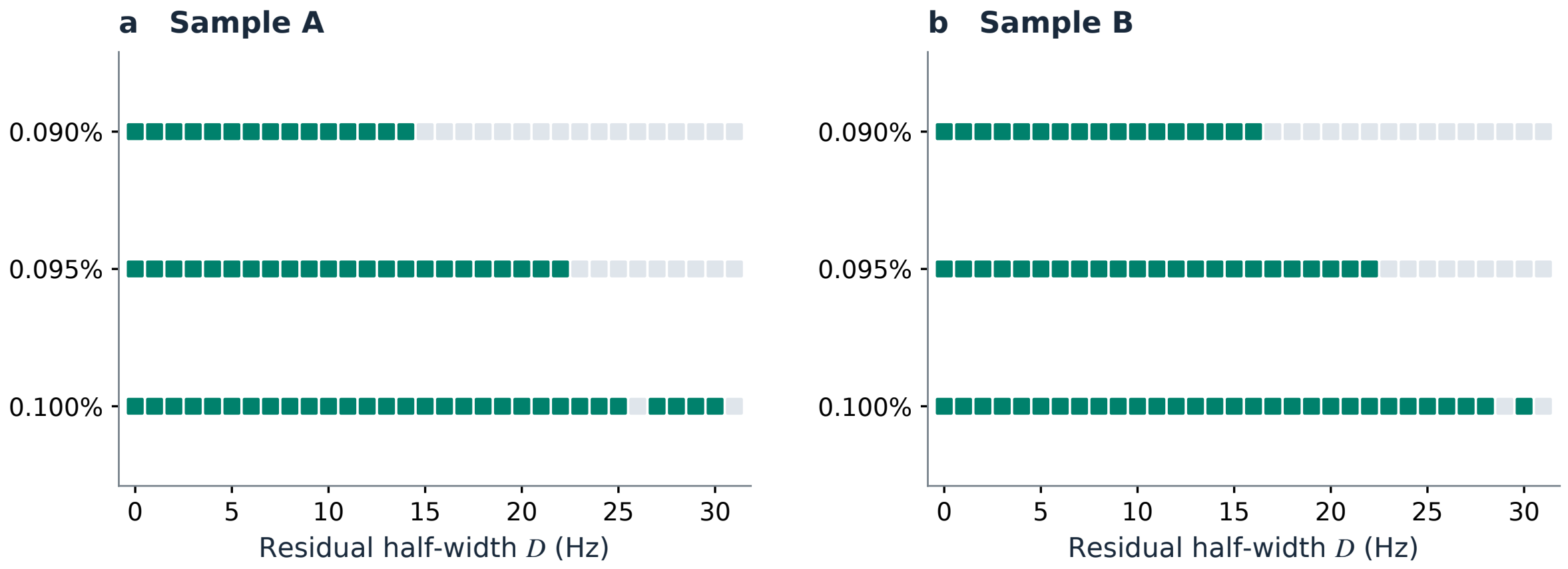

**Fig. F1. Effect of the design limit on the time saving.** Each square corresponds to an integer half-width, with a cooling time constant of 100 μs and 320 evaluation points per centre. Green indicates a shorter mean local time for the adaptive procedure with both procedures meeting the 99% requirement. Grey indicates that these joint conditions are not met. The assessment limit remains 0.1% in every row.

At a design limit of 0.090% both samples give a time saving through 14 Hz. At 0.095% this range extends to 22 Hz. With no margin it extends continuously to 25 Hz, with additional isolated intervals. The rapid changes arise in part because a continuous change of the predicted infidelity can cause a discrete change in preparation time.

In a separate calculation with 64 perturbations per centre and a design limit of 0.095%, reducing the cooling time constant to 50 μs gives time savings of 12.6 and 18.1 μs at 20 Hz. Increasing it to 200 μs gives 67.1 and 95.4 μs. The fractional reductions in the abstract refer specifically to the 100 μs calculation.

## 4. Checks on the preparation and control assumptions

To examine the sensitivity of the 99% criterion to numerical sampling, we retain the chosen actions at 17 values of the half-width and evaluate them using two additional sets of 2,048 perturbations per centre. The mean adaptive passing fractions over A and B at 31 and 32 Hz are 99.08% and 98.35%, respectively. The grouped reference is not reoptimised in this check. These additional evaluations test numerical sampling at fixed waveforms. They provide no estimate of the uncertainty associated with choosing different transport paths.

The margin in the preparation rule can lead to cooling even when the requirement would be met on average without it. For example, at 10 Hz the minimum grouped cooling fractions in A and B are 52.89% and 39.29%, respectively. The adaptive procedure in Fig. 6 calls for cooling in 4.17% and 0% of cases, respectively. The direct passing fraction in A is already above 99%. Thus one could dispense with cooling in both samples at this particular setting if only the ensemble requirement were imposed.

The choice of frequency used to assess the gate is also consequential. In a separate 64-point calculation at 10 Hz for A, replacing the free phase slope of mode 30 by the weak-probe frequency gives a minimum grouped cooling fraction of 30.24% and an adaptive cooling fraction of 4.17%. Quantitative estimates of cooling requirements are sensitive to the model used to describe the driven motion.

## 5. Additional control latency

In a numerical timing test, choosing the nearest frequency setting from six supplied complex amplitudes took 0.6 μs at the median and 0.7 μs at the 99th percentile over 9,600 calls of a compiled routine. This calculation omits transport integration, determination of the frequency centre, communication and switching. It also omits the search over preparations in Fig. 6. The time available for all additional operations in series is the positive difference in Fig. 6e. For example, allowing an additional 10 μs in series reduces the savings at 20 Hz to 22.20 and 34.14 μs.

## 6. Dependence on the fidelity requirement

In a separate test of sample A with a 150 μs pulse at 20 Hz and an infidelity limit of 0.04%, no cases passed with either the calibrated or the jointly adjusted gate without cooling. Establishing a benefit at this higher fidelity would require a further study of the available gate operations and state preparation.